\documentclass[preprint,12pt]{elsarticle}
\usepackage{amsmath,amssymb}
\usepackage{booktabs}
\usepackage{graphicx}

\journal{Annals of Physics}

\begin{document}

\begin{frontmatter}

\title{Critical charges and zero-energy level crossings of the Coulomb--Dirac problem with an anomalous magnetic moment\tnoteref{dedic}}

\tnotetext[dedic]{Dedicated to the memory of Julio Auto-Neto.}

\author{C. A. S. Almeida}
\ead{carlos@fisica.ufc.br}
\address{Departamento de F\'{\i}sica, Universidade Federal do Cear\'{a} (UFC), Campus do Pici, 60455-760 Fortaleza, Cear\'{a}, Brazil}

\begin{abstract}
Thaller conjectured in 1992 that, for an electron with an anomalous
magnetic moment in the Coulomb field of a point nucleus of charge $Z$,
levels with opposite Dirac quantum numbers $k$ and $-k$ cross exactly
at zero energy. Combining a reflection of the radial variable with the
Stokes structure of the radial equations, we prove that the radial
operators with $k$ and $-k$ have a zero eigenvalue at the same charge
whenever the monodromy around the origin has trace different from 2.
The criterion holds for every charge and every value of the anomaly,
and it locates the failures of the pairing. For the physical anomaly,
$a=\alpha/2\pi$, a level with $k=+2$ crosses zero energy without a
partner near $Z\alpha=\sqrt{3}$, where the trace equals 2, and the
radial quantum numbers of the paired states differ by $|k|$, as proved
by Ling for $Z\alpha\geq|k|$, so that Thaller's rule holds only for
$|k|=1$. We also derive a leading-order matching condition that
reproduces the computed critical charges to within $0.34\%$ and
explains why the $2p_{1/2}$ level reaches the lower continuum at
$Z=147.17$, before the $1s_{1/2}$ level at $Z=159.32$. We find
numerically that the levels reach the threshold with finite slopes
given by the Hellmann--Feynman formula, and that the Uehling correction
shifts the crossing away from zero energy.

\end{abstract}

\begin{keyword}
Dirac equation \sep anomalous magnetic moment \sep supercritical Coulomb field \sep critical charge \sep Stokes phenomenon
\end{keyword}

\end{frontmatter}

\section{Introduction}
\label{sec:intro}

The Sommerfeld formula for the $ns_{1/2}$ and $np_{1/2}$
levels of a point Coulomb nucleus ceases to yield real
energies when $Z\alpha>1$. In this regime the Coulomb--Dirac operator has no
distinguished self-adjoint extension, and a boundary
condition at the origin must be chosen. Pomeranchuk and Smorodinsky showed that the problem is regularized by the finite size of the nucleus \cite{Pomeranchuk1945}, and on this basis Zeldovich and Popov developed the theory of the so-called critical charge, at which the $1s_{1/2}$ level reaches the lower continuum and the vacuum becomes unstable, with spontaneous emission of positrons \cite{Zeldovich1972,Popov2001}. For an extended nucleus the $1s_{1/2}$ level reaches the lower continuum at $Z_{\rm cr}\simeq172$ \cite{Greiner1985}. The value of the critical charge depends on the physics assumed at short distances. Rafelski, Fulcher and Greiner replaced Maxwell electrodynamics by nonlinear Lagrangians of the Born--Infeld type, which impose an upper limit on the electric field of the nucleus, and found that the $1s_{1/2}$ level then reaches the lower continuum at $Z=215$ instead of $Z=174$, the value obtained in their nuclear model with Maxwell equations \cite{Rafelski1971,Rafelski1973}.

Barut and Kraus proposed a different regularization \cite{BarutKraus1975,Barut1976}. They noticed that the Pauli term of the electron couples to the electric field of the nucleus through an interaction that falls as $r^{-2}$, and therefore dominates the Coulomb term near the origin. Behncke proved that with this term the Dirac Hamiltonian is essentially self-adjoint for every value of $Z$ \cite{Behncke1980}, and Gesztesy, Simon and Thaller gave a new proof by operator methods \cite{Gesztesy1985}. They regarded this result as one of the reasons to doubt that the difficulties of the Coulomb--Dirac problem at $Z\alpha>1$ have a direct physical meaning. Behncke determined the essential spectrum and left the discrete spectrum in the Coulomb case as an open problem. Kalf and Schmidt later studied the spectral stability of the eigenvalues as the anomaly tends to zero, for couplings below the critical one \cite{KalfSchmidt2003,Schmidt2004}. They found that the eigenvalues with $k<0$ converge to the Dirac values, whereas for $k>0$ there are exceptional couplings at which the limit involves a shift in the eigenvalue numbers, accompanied by additional oscillations of the eigenfunctions close to the origin, and they referred to further conjectures in Thaller's book \cite{Thaller1992}.

The discrete spectrum for $Z\alpha>1$ has been computed numerically, independently, by several authors. Thaller computed the $ns_{1/2}$ and $(n+1)p_{1/2}$ levels for $n\leq3$ as functions of the coupling constant up to $Z\alpha\simeq1.75$, for $a=0.00116$ (Fig.~7.1 of Ref.~\cite{Thaller1992}, where the anomaly is denoted by $\mu_a=a/2=0.00058$). In his figure the $1s_{1/2}$ and $2p_{1/2}$ levels meet at $E=0$ near $Z\simeq144$ and reach the lower continuum near $Z\simeq147$ and $Z\simeq160$, and the pairs $2s_{1/2}$, $3p_{1/2}$ and $3s_{1/2}$, $4p_{1/2}$ also meet at $E=0$. On the basis of these results he conjectured that whenever a level $E_{n,k}$ with $k<0$ vanishes at some value of the coupling, the level $E_{n+1,-k}$ vanishes at the same value, and he noted that the same crossings occur for $|k|=2,3$ \cite[p.~219]{Thaller1992}. Sveshnikov and Khomovskii studied the same problem in a series of papers \cite{Sveshnikov2012,Sveshnikov2013,Sveshnikov2016}, in which the Pauli term is treated as an effective interaction within the Furry picture. They identified the level that dives first as the $2p_{1/2}$ level, at $Z=147$, and found that in general the $(n+1)p_{1/2}$ level lies below the $ns_{1/2}$ level once the energies become negative. They also observed that these levels cross at $E=0$, and they related the crossing to a reflection of the radial variable that exchanges the radial equations of the two levels. Since the origin is an essential singularity of the radial equations, the reflection does not connect the two half lines, and the exact location of the crossings was established by them only numerically \cite{Sveshnikov2013}. Their analysis was also applied to extended nuclei with a quark structure \cite{Sveshnikov2013,Sveshnikov2016}, where the anomalous moment shifts the critical charge by one to three units.

The behavior of the levels for $Z\alpha>1$ in this model was studied numerically, earlier than in the works above, in the M.Sc. thesis of the present author, defended in 1984 \cite{Almeida1984}, and in a 1990 preprint with Auto-Neto \cite{Almeida1990}. Neither work was submitted to a journal at the time, in part because a Pauli term in the tree-level Lagrangian met with resistance from the referees consulted by the authors, and the preprint was made available only recently. In these works the critical charges $Z_{\rm cr}=159$ and $198$ were obtained for the $1s_{1/2}$ and $2s_{1/2}$ levels with $a=\alpha/2\pi$, and $164$ and $209$ with $a=\alpha/\pi$, while the $2p_{1/2}$ level could not be treated by the numerical method employed. Grandy summarized the main result in his book on relativistic quantum mechanics, where the thesis is cited as Almeida (1985), with $Z_{\rm cr}\simeq159$ for the $1s_{1/2}$ level \cite[p.~152]{Grandy1991}.

Kapengut, Kiessling, Ling and Tahvildar-Zadeh characterized the discrete spectrum of hydrogenic ions with an anomalous magnetic moment in the Reissner--Weyl--Nordstr\"{o}m spacetime of a point nucleus \cite{Kapengut2026}. Their numerics reproduce the level pattern of Fig.~7.1 of Ref.~\cite{Thaller1992}, and they list as open, among others, the question of whether the crossings conjectured by Thaller occur exactly at $E=0$, and the questions of whether the eigenvalue curves reach the lower continuum with a finite slope, whether the threshold energy $E=-m$ belongs to the point spectrum at the critical charge, and whether the $1s_{1/2}$ level is the ground state. In the naked-singularity sector of that spacetime they exclude a threshold eigenvalue by means of an earlier necessary condition.

Ling has recently proved Thaller's conjecture in a corrected form \cite{Ling2026}. He constructed an explicit intertwiner, polynomial in $1/r$, between the radial systems with $k$ and $-k$ at zero energy, and showed that for $Z\alpha\geq|k|$ and $a<1/k^2$ the zero-energy states pair, the state with $k=-|k|$ and radial quantum number $n$ being paired with the state with $k=+|k|$ and radial quantum number $n+|k|$. Thaller's rule, with a shift of one, therefore holds only for $|k|=1$.

Our approach to the conjecture is different and complementary. We complete the reflection argument of Ref.~\cite{Sveshnikov2013} by a connection argument between the singular points at the origin and at infinity in the complex plane, and we prove that the radial operators with $k$ and $-k$ have a zero eigenvalue at the same charge whenever the monodromy of the radial equations around the origin has trace different from 2. This criterion requires neither $Z\alpha\geq|k|$ nor a small anomaly, and it identifies where the pairing can fail. Near $Z\alpha=\sqrt3$ the trace equals 2, and a level with $k=+2$ crosses $E=0$ without a partner, in the regime where Kalf and Schmidt found a shift in the eigenvalue numbers for $k>0$. For the physical anomaly, a Hill-determinant identity and interval arithmetic give an independent check of the condition in the charge ranges that contain the crossings found numerically, and the radial quantum numbers of the paired states, obtained by counting the Pr\"ufer phase, agree with Ling's theorem.

We also obtain a leading-order condition for the critical charges by matching the Whittaker solution near the origin to the Bessel solution at $E=-m$, the analogue for the Pauli term of the conditions of Popov for an extended nucleus \cite{Zeldovich1972,Popov2001} and of Sveshnikov and Khomovskii for a Coulomb potential with a cutoff \cite{SveshnikovTMP2012}, and we use it to explain the order in which the levels reach the lower continuum. Finally, we find that the levels reach $E=-m$ with the finite slope given by the Hellmann--Feynman formula, and that the Uehling correction lowers the critical charges by less than one unit and removes the exact crossing at zero energy.

The paper is organized as follows. In Sec.~\ref{sec:radial} we write the radial equations and the short-distance solution, and in Sec.~\ref{sec:critical} we derive the critical condition. The critical charges are given in Sec.~\ref{sec:results} and the level ordering in Sec.~\ref{sec:ordering}. The crossings at zero energy are studied in Sec.~\ref{sec:zero}. In Sec.~\ref{sec:validity} we discuss the range of validity of the model, and Sec.~\ref{sec:conclusions} contains our conclusions. The numerical method is described in \ref{app:numerics}.

\section{Radial equations and short-distance solution}
\label{sec:radial}

We use units $\hbar=c=m=1$ and the dimensionless radial variable $x=mr$. With the Pauli term of strength $a$ (the anomaly of the magnetic moment in units of the Bohr magneton), the radial Dirac equations for an electron in the Coulomb field of a point nucleus read \cite{Barut1976,Almeida1990}
\begin{align}
\frac{dU_1}{dx}+\left(\frac{k}{x}-\frac{aZ\alpha}{2x^2}\right)U_1&=\left(1+E+\frac{Z\alpha}{x}\right)U_2,\label{eq:radial1}\\
\frac{dU_2}{dx}-\left(\frac{k}{x}-\frac{aZ\alpha}{2x^2}\right)U_2&=\left(1-E-\frac{Z\alpha}{x}\right)U_1,\label{eq:radial2}
\end{align}
where $k=\mp(j+1/2)$ for $j=l\pm 1/2$. The sign of the Pauli term in Eqs.~(\ref{eq:radial1}) and (\ref{eq:radial2}) is the physical one for the electron. For small $Z$ it raises the $s_{1/2}$ levels and lowers the $p_{1/2}$ levels with respect to the Dirac values, which is the pattern of the anomalous moment contribution to the Lamb shift. At $Z=100$ and $a=\alpha/2\pi$, for instance, we find $E_{2s}=0.91774$ and $E_{2p_{1/2}}=0.91746$, while the Dirac value common to both levels is $0.91753$.

For $x\ll 1$ the terms $1\pm E$ may be neglected. With $y=aZ\alpha/x$ the function $y^{1/2}U_1$ satisfies the Whittaker equation, and the solution that vanishes at the origin is \cite{Almeida1990}
\begin{equation}
U_1=A\,y^{-1/2}\,W_{k+1/2,\,i\nu}(y),\qquad \nu=\sqrt{Z^2\alpha^2-k^2},
\label{eq:whittaker}
\end{equation}
with $U_2$ obtained from Eq.~(\ref{eq:radial1}). Since $W_{\kappa,\mu}(y)\sim y^{\kappa}e^{-y/2}$ for $y\to\infty$, the wave function decays as $\exp(-aZ\alpha/2x)$ at the origin for every $Z$. This is the mechanism behind the essential self-adjointness proved by Behncke \cite{Behncke1980}. The Pauli term produces a repulsive core of radius
\begin{equation}
x_0\sim \frac{aZ\alpha}{2},
\label{eq:core}
\end{equation}
which plays the role of the nuclear radius in the usual treatment.

In the region $x_0\ll x\ll 1$ we use the expansion of the Whittaker function for small argument \cite{DLMF},
\begin{equation}
W_{\kappa,\mu}(y)=\frac{\Gamma(-2\mu)}{\Gamma(\tfrac12-\mu-\kappa)}M_{\kappa,\mu}(y)+\frac{\Gamma(2\mu)}{\Gamma(\tfrac12+\mu-\kappa)}M_{\kappa,-\mu}(y),
\end{equation}
with $M_{\kappa,\pm\mu}(y)\simeq y^{1/2\pm\mu}$, which gives
\begin{equation}
U_1\simeq A\left[\frac{\Gamma(-2i\nu)}{\Gamma(-k-i\nu)}\,(aZ\alpha)^{i\nu}\,x^{-i\nu}+\frac{\Gamma(2i\nu)}{\Gamma(-k+i\nu)}\,(aZ\alpha)^{-i\nu}\,x^{i\nu}\right].
\label{eq:inner}
\end{equation}
The two terms are complex conjugate to each other, so that $U_1$ is real and oscillates as $\cos(\nu\ln x+\varphi_{\rm in})$. The phase $\varphi_{\rm in}$ is fixed by the Pauli term and replaces the arbitrary phase of a self-adjoint extension of the minimally coupled problem.

\section{Threshold solution and critical condition}
\label{sec:critical}

At the threshold energy $E=-1$ and for $x\gg x_0$, where the Pauli term may be neglected, Eq.~(\ref{eq:radial1}) gives $U_2=(xU_1'+kU_1)/Z\alpha$. Substituting this into Eq.~(\ref{eq:radial2}) we obtain
\begin{equation}
x^2U_1''+xU_1'+\left(\nu^2-2Z\alpha\,x\right)U_1=0 .
\end{equation}
In the variable $z=\sqrt{8Z\alpha x}$ this is the modified Bessel equation of order $2i\nu$, and the solution that decreases at infinity is
\begin{equation}
U_1=B\,K_{2i\nu}\!\left(\sqrt{8Z\alpha x}\right).
\label{eq:bessel}
\end{equation}
Since $K_{2i\nu}(z)\sim(\pi/2z)^{1/2}e^{-z}$, the threshold solution decays as $\exp(-\sqrt{8Z\alpha x})$ and is square integrable. The threshold energy therefore belongs to the point spectrum at the critical charge, as in the case of an extended nucleus \cite{Zeldovich1972}. For $z\ll1$,
\begin{equation}
U_1\simeq\frac{B}{2}\left[\Gamma(2i\nu)\,(2Z\alpha)^{-i\nu}\,x^{-i\nu}+\Gamma(-2i\nu)\,(2Z\alpha)^{i\nu}\,x^{i\nu}\right].
\label{eq:outer}
\end{equation}

\begin{figure}[ht]
\centering
\includegraphics[width=0.85\textwidth]{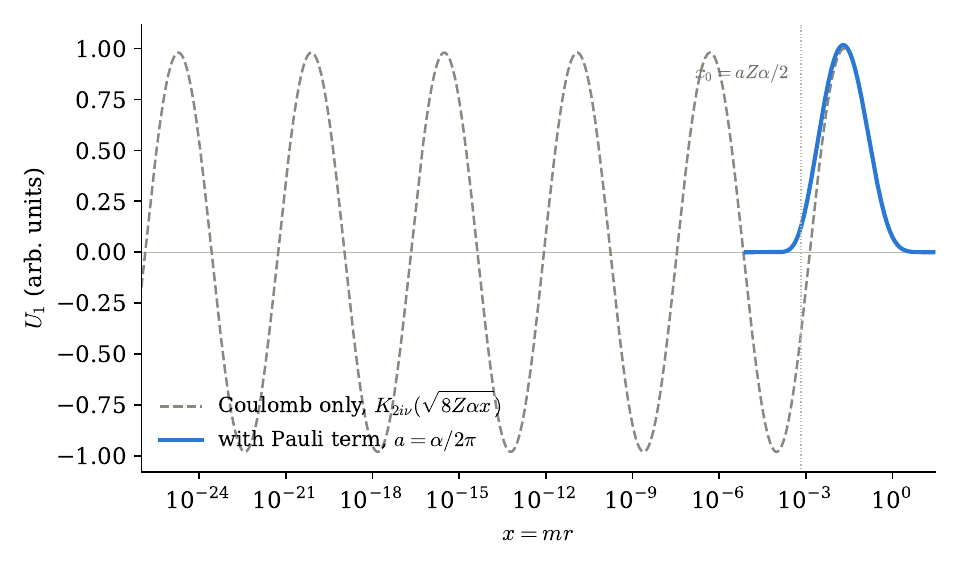}
\caption{Upper component $U_1$ of the threshold state of the $1s_{1/2}$ level at $Z=Z_{\rm cr}=159.32$ and $E=-m$, for $a=\alpha/2\pi$ (solid line), compared with the Coulomb solution $K_{2i\nu}(\sqrt{8Z\alpha x})$ without the Pauli term (dashed line). The vertical line marks the core radius $x_0=aZ\alpha/2$. Note the logarithmic scale of $x$.}
\label{fig:threshold}
\end{figure}

Figure~\ref{fig:threshold} shows the threshold solution of the $1s_{1/2}$ level at its critical charge. Without the Pauli term, the Bessel solution (\ref{eq:bessel}) oscillates as $\cos(\nu\ln x+\varphi)$ an infinite number of times as $x\to0$, and nothing fixes the phase $\varphi$. This is the fall to the center that makes the minimally coupled problem ill defined for $Z\alpha>1$. With the Pauli term the solution follows the Bessel function down to $x\sim x_0$ and vanishes below it, and the phase is fixed by Eq.~(\ref{eq:inner}). The figure is an updated version of Fig.~2 of Ref.~\cite{Almeida1990}.

The critical charge is the value of $Z$ for which Eqs.~(\ref{eq:inner}) and (\ref{eq:outer}) describe the same function in the overlap region $x_0\ll x\ll(8Z\alpha)^{-1}$. Equating the ratios of the coefficients of $x^{i\nu}$ and $x^{-i\nu}$ we obtain
\begin{equation}
\left(2aZ^2\alpha^2\right)^{2i\nu}=\frac{\Gamma(2i\nu)^2\,\Gamma(-k-i\nu)}{\Gamma(-2i\nu)^2\,\Gamma(-k+i\nu)} .
\end{equation}
Both sides have unit modulus, and taking the phases we arrive at the critical condition
\begin{equation}
\nu\,\ln\!\left(2aZ^2\alpha^2\right)=2\arg\Gamma(2i\nu)-\arg\Gamma(i\nu-k)+n\pi,\qquad n\in\mathbb{Z},
\label{eq:critical}
\end{equation}
where the arguments are taken along continuous branches of $\ln\Gamma$. Each integer $n$ gives the critical charge of one level of a given $k$. The two expansions (\ref{eq:inner}) and (\ref{eq:outer}) hold simultaneously only in an overlap region $aZ\alpha\ll x\ll(8Z\alpha)^{-1}$, which requires $aZ^2\alpha^2\ll1$. Equation~(\ref{eq:critical}) is therefore the leading term of an asymptotic condition, with corrections of relative order $x_0/x$ and $Z\alpha x$, and its accuracy is quantified numerically in Sec.~\ref{sec:results}.

Equation~(\ref{eq:critical}) has the structure of the condition obtained by Popov for an extended nucleus \cite{Popov2001,Zeldovich1972}, with the nuclear radius replaced by the core radius (\ref{eq:core}). At this order the anomaly parameter enters only through $\nu\ln a$. Since $\nu$ is small near the critical charge, a change of $a$ by a factor of two shifts $Z_{\rm cr}$ by a few units only, which explains the weak dependence on $a$ observed in Ref.~\cite{Almeida1990}. The logarithmic dependence on the short-distance scale is the one expected for a Hamiltonian with an inverse-square interaction beyond its critical coupling \cite{Kaplan2009}.

\section{Critical charges}
\label{sec:results}

Table~\ref{tab:zcr} compares the critical charges given by Eq.~(\ref{eq:critical}) with those obtained by direct integration of Eqs.~(\ref{eq:radial1}) and (\ref{eq:radial2}) at $E=-1$, with the method described in \ref{app:numerics}. The values obtained by direct integration are stable to the fourth decimal place under changes of the inner starting point, of the outer starting point and of the matching point. The closed-form condition agrees with the direct
integration to within $0.08\%$ for the $s_{1/2}$ levels
and $0.34\%$ for the $p_{1/2}$ levels listed in Table \ref{tab:zcr}. The difference comes from the terms neglected in the overlap region, which are of relative order $x_0/x$ and $Z\alpha x$.

The last two columns give the values of Refs.~\cite{Almeida1990} and \cite{Sveshnikov2013}. The values of Ref.~\cite{Almeida1990} are the largest integers $Z$ for which the level lies above $-m$, and all of them are confirmed by the present calculation. The integer values of Ref.~\cite{Sveshnikov2013} agree with ours to within one unit, although the rounding convention is not stated there. Sveshnikov and Khomovskii used the measured anomaly $a_e=0.00115965$ instead of $\alpha/2\pi=0.00116141$. With $a_e$ we obtain $Z_{\rm cr}=159.31$ for the $1s_{1/2}$ level and $147.16$ for the $2p_{1/2}$ level, so that the difference between the two choices is irrelevant at the precision of the integer values.

\begin{table}[ht]
\centering
\caption{Critical charges of the point nucleus with an anomalous magnetic moment. The column ``With Uehling'' gives the result of direct integration with the Uehling potential added to the Coulomb potential (Sec.~\ref{sec:validity}). The values of Ref.~\cite{Almeida1990} are the largest integers $Z$ for which the level lies above $-m$. The values of Ref.~\cite{Sveshnikov2013} are integers obtained with the measured anomaly $a_e$. Empty entries were not computed in the corresponding reference.}
\label{tab:zcr}
\begin{tabular}{lccccccc}
\toprule
Level & $a$ & Eq.~(\ref{eq:critical}) & Direct & With Uehling & Ref.~\cite{Almeida1990} & Ref.~\cite{Sveshnikov2013}\\
\midrule
$1s_{1/2}$ & $\alpha/2\pi$ & 159.26 & 159.32 & 158.79 & 159 & 159\\
$2s_{1/2}$ & $\alpha/2\pi$ & 198.60 & 198.64 & 197.97 & 198 & 198\\
$3s_{1/2}$ & $\alpha/2\pi$ & 244.40 & 244.42 & 243.61 &  & 244\\
$2p_{1/2}$ & $\alpha/2\pi$ & 147.45 & 147.17 & 146.40 &  & 147\\
$3p_{1/2}$ & $\alpha/2\pi$ & 187.50 & 187.37 & 186.64 &  & 187\\
$4p_{1/2}$ & $\alpha/2\pi$ & 235.01 & 234.92 & 234.07 &  & 235\\
$1s_{1/2}$ & $\alpha/\pi$ & 164.38 & 164.50 & 164.03 & 164 & \\
$2s_{1/2}$ & $\alpha/\pi$ & 209.89 & 209.96 & 209.36 & 209 & \\
$2p_{1/2}$ & $\alpha/\pi$ & 150.87 & 150.37 & 149.70 &  & \\
\bottomrule
\end{tabular}
\end{table}

The dependence on $a$ has a simple consequence. At fixed $Z$, the change $\ln a\to\ln a-\pi/\nu$ shifts the left side of Eq.~(\ref{eq:critical}) by $-\pi$, which is absorbed by $n\to n-1$. To leading order, the values $a_j$ for which a level of given $k$ is critical at a given charge therefore satisfy $a_{j+1}/a_j\to e^{-\pi/\nu}$ as $a_j\to0$, and each step toward smaller $a$ brings one more level to the threshold. At $Z=159.3244$, where $\nu=0.5931$ and $e^{\pi/\nu}=199.75$, direct integration gives for $k=-1$ the critical values $a=1.4730\times10^{-10}$, $2.9424\times10^{-8}$, $5.8767\times10^{-6}$ and $1.1614\times10^{-3}$, with ratios $199.75$, $199.73$ and $197.63$. The last ratio deviates from the limit because the corrections of order $x_0$ grow with $a$. This multiplicative periodicity in the anomaly is the counterpart of the periodicity in $\ln\delta$ found by Sveshnikov and Khomovskii for a Coulomb potential cut off at a radius $\delta$ \cite{SveshnikovTMP2012}, and it shows that, at leading order, the critical charges depend on the short-distance physics only through the phase it imposes on the oscillations (\ref{eq:inner}).

\begin{figure}[ht]
\centering
\includegraphics[width=0.85\textwidth]{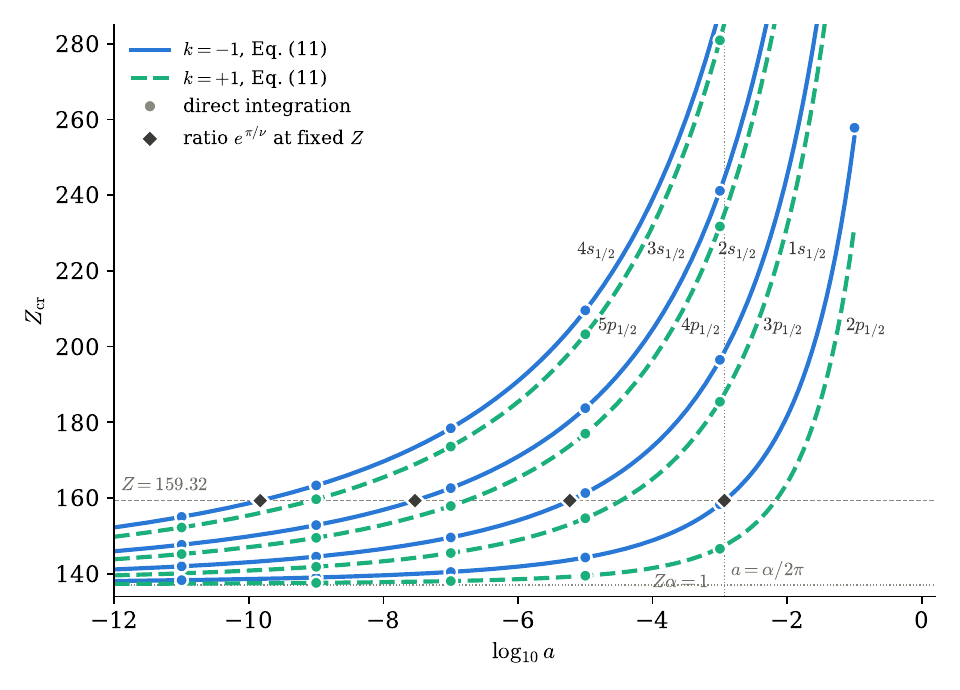}
\caption{Critical charges of the $ns_{1/2}$ levels ($k=-1$, solid lines) and of the $(n+1)p_{1/2}$ levels ($k=+1$, dashed lines), for $n=1,\dots,4$, as functions of the anomaly $a$. The lines give the closed-form condition (\ref{eq:critical}) and the circles the direct integration of Eqs.~(\ref{eq:radial1}) and (\ref{eq:radial2}). The diamonds mark the values of $a$ for which a $k=-1$ level is critical at $Z=159.32$, whose ratios approach $e^{\pi/\nu}\simeq200$ as $a\to0$. The vertical line marks $a=\alpha/2\pi$.}
\label{fig:zcra}
\end{figure}

Figure~\ref{fig:zcra} shows the critical charges of the first four levels with $k=-1$ and $k=+1$ as functions of $a$. As $a$ decreases, every level approaches $Z\alpha=1$, where $\nu\to0$, and to leading order the curves for consecutive levels are copies of each other shifted by $\pi/\nu$ in $\ln a$. For the largest values of $a$ in the figure the parameter $aZ^2\alpha^2$ is no longer small, and the closed-form curves depart from the direct integration.

\section{Level ordering and diving}
\label{sec:ordering}

\begin{figure}[ht]
\centering
\includegraphics[width=0.85\textwidth]{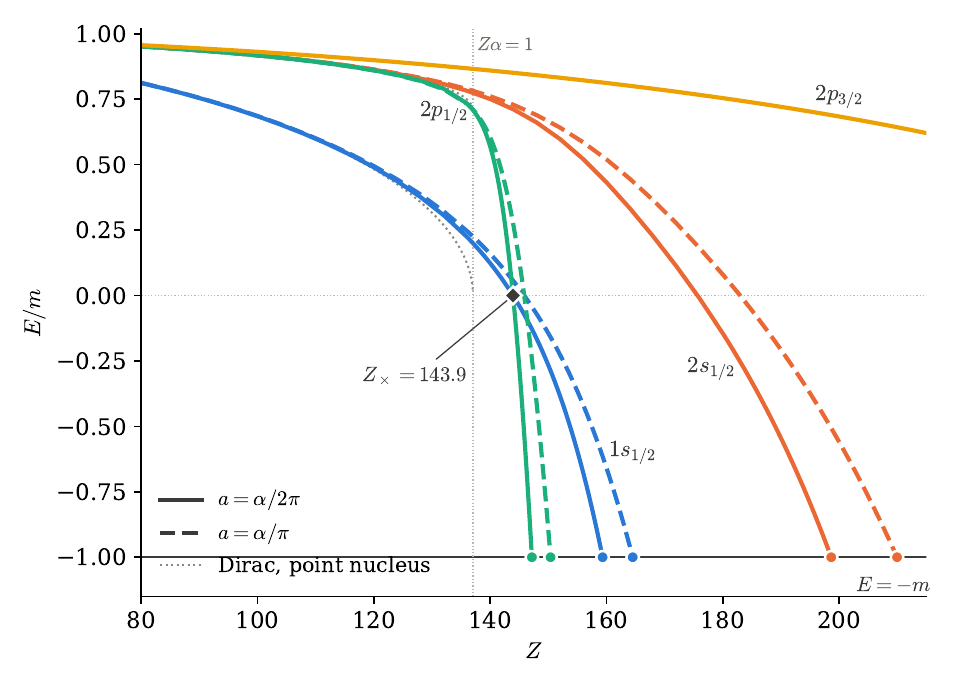}
\caption{Energies of the $1s_{1/2}$, $2s_{1/2}$, $2p_{1/2}$ and $2p_{3/2}$ levels of the point nucleus with the Pauli term, for $a=\alpha/2\pi$ (solid lines) and $a=\alpha/\pi$ (dashed lines). The dotted lines give the Dirac energies of the point
nucleus without the Pauli term. The Sommerfeld formula
applies for $Z\alpha<1$ to the $s_{1/2}$ and $p_{1/2}$
levels ($|k|=1$), and for $Z\alpha<2$ to the $2p_{3/2}$
level ($|k|=2$). The circles mark the critical charges and the diamond marks the crossing of the $1s_{1/2}$ and $2p_{1/2}$ levels for $a=\alpha/2\pi$. The $2p_{3/2}$ curves for the two values of $a$ coincide on this scale.}
\label{fig:EZ}
\end{figure}

The energies of the $1s_{1/2}$, $2s_{1/2}$, $2p_{1/2}$ and $2p_{3/2}$ levels are shown in Fig.~\ref{fig:EZ}, which updates Fig.~1 of Ref.~\cite{Almeida1990} with the $2p_{1/2}$ level. For $Z\alpha<1$ the $2p_{1/2}$ level follows closely the Dirac value, from which it is shifted downward by the Pauli term. At $Z=120$ we obtain $E_{2p_{1/2}}=0.86040$, to be compared with the Dirac value $0.86107$, while $E_{1s}=0.48981$. Beyond $Z\alpha=1$ the $2p_{1/2}$ level falls much faster than the $1s_{1/2}$ level. At $Z=137$ we find $E_{2p_{1/2}}=0.7098$ and $E_{1s}=0.2007$, and at $Z=145$ we find $E_{2p_{1/2}}=-0.2755$ and $E_{1s}=-0.0396$. The two levels cross at $Z_\times=143.92$, at zero energy, as shown in Sec.~\ref{sec:zero}. These values agree with those of Sveshnikov and Khomovskii \cite{Sveshnikov2012,Sveshnikov2013} and with Fig.~7.1 of Ref.~\cite{Thaller1992}.

Sveshnikov and Khomovskii attributed the fast fall of the $p_{1/2}$ levels to the opposite signs of the Pauli contribution for the $s_{1/2}$ and $p_{1/2}$ states \cite{Sveshnikov2013}. The critical condition (\ref{eq:critical}) makes this quantitative. For $|k|=1$ the only dependence on the sign of $k$ is in the term $\arg\Gamma(i\nu-k)$. From $\Gamma(1+i\nu)=i\nu\,\Gamma(i\nu)$ and $\Gamma(i\nu-1)=\Gamma(i\nu)/(i\nu-1)$ we obtain
\begin{equation}
\arg\Gamma(i\nu+1)-\arg\Gamma(i\nu-1)=\frac{\pi}{2}-\arctan\nu \pmod{\pi},
\label{eq:phaseshift}
\end{equation}
so that the right side of Eq.~(\ref{eq:critical}) for $k=+1$ exceeds that for $k=-1$ by $\pi/2-\arctan\nu$. The left side is negative and its modulus grows with $\nu$, since $2aZ^2\alpha^2\ll1$. The condition for the $2p_{1/2}$ level is therefore met with a left side smaller in modulus than for the $1s_{1/2}$ level, and the $2p_{1/2}$ level becomes critical at a smaller value of $\nu$. Indeed, at the critical charges we find $\nu=0.3915$ for the $2p_{1/2}$ level and $\nu=0.5931$ for the $1s_{1/2}$ level. The same argument applies to each pair of levels $ns_{1/2}$ and $(n+1)p_{1/2}$, which reach the lower continuum in the order given in Table~\ref{tab:zcr}.

As a consequence, the $1s_{1/2}$ level is not the lowest bound level for $Z_\times<Z<147.17$. In this range the lowest level is the $2p_{1/2}$ level, which is the first to reach the lower continuum, about twelve units below the critical charge of the $1s_{1/2}$ level. This ordering, already visible in Fig.~7.1 of Ref.~\cite{Thaller1992} and identified explicitly by Sveshnikov and Khomovskii \cite{Sveshnikov2012}, is the opposite of the one found for an extended nucleus, for which the $1s_{1/2}$ level dives first \cite{Greiner1985}.

Numerically, the levels reach $E=-1$ with a finite slope. Since the threshold state is normalizable, as shown in Sec.~\ref{sec:critical}, the slope at the critical charge is given by the Hellmann--Feynman formula evaluated with the threshold state $\psi_{\rm cr}=(U_1,U_2)$,
\begin{equation}
\left.\frac{dE}{dZ}\right|_{Z_{\rm cr}}=\frac{\langle\psi_{\rm cr}|\partial_ZH|\psi_{\rm cr}\rangle}{\langle\psi_{\rm cr}|\psi_{\rm cr}\rangle}
=-\alpha\,\frac{\int_0^\infty\left[(U_1^2+U_2^2)/x+a\,U_1U_2/x^2\right]dx}{\int_0^\infty(U_1^2+U_2^2)\,dx},
\label{eq:HF}
\end{equation}
where the first term in the numerator comes from the Coulomb potential and the second from the Pauli term. Both $Z\alpha$ and the strength $aZ\alpha/2$ of the Pauli term are proportional to $Z$, so that $\partial_ZH=(H-H_0)/Z$, with $H_0$ the free radial Dirac operator, and Eq.~(\ref{eq:HF}) can also be written as $dE/dZ=-(1+\langle H_0\rangle_{\rm cr})/Z$.

The formula (\ref{eq:HF}) requires the eigenvalue condition to be differentiable at the threshold, where the eigenvalue is no longer isolated from the essential spectrum. Let $D(Z,E)$ be the Wronskian $U_1^{\rm in}U_2^{\rm out}-U_2^{\rm in}U_1^{\rm out}$ at $x_m$ of the solution that vanishes at the origin and of the solution that decays at infinity, the latter normalized at a finite radius, $U_1^{\rm out}(R)=1$, which avoids the singular normalization of the asymptotic form as $(1-E^2)^{1/2}\to0$. Differentiating Eqs.~(\ref{eq:radial1}) and (\ref{eq:radial2}) with respect to $E$ we obtain, for each of these solutions,
\begin{equation}
\frac{d}{dx}\left(U_2\,\partial_EU_1-U_1\,\partial_EU_2\right)=U_1^2+U_2^2 ,
\label{eq:wronskE}
\end{equation}
so that at a zero of $D$ the derivative $\partial_ED$ is proportional to the norm of the eigenfunction, provided the boundary terms vanish at $x=0$ and $x=\infty$. At the origin they vanish because of the factor $\exp(-aZ\alpha/2x)$. For large $x$ and $E\to-1^+$ the decaying solution behaves as $\exp[-\int^xq(x',E)\,dx']$, with $q^2\simeq1-E^2+2Z\alpha|E|/x'$, and the derivative of the exponent with respect to $E$ grows only as $x^{3/2}/(3\sqrt{2Z\alpha})$. This WKB estimate indicates that the boundary term at infinity vanishes uniformly for $-1\leq E<-1+\delta$, so that $\partial_ED$ has a finite one-sided limit at $E=-1$, and a one-sided implicit function theorem then gives a branch $E(Z)$ with $E(Z_{\rm cr})=-1$ and the slope (\ref{eq:HF}). A complete proof requires uniform estimates for the Coulomb solutions near the threshold, which can be obtained from the uniform asymptotic expansions of the Whittaker functions for large first index \cite{DLMF}, and we do not carry it out here. Finiteness of the slope does not imply that it is nonzero, and for the levels computed below this follows from the numerical values. For a short-range potential the decaying solution is $\exp(-\lambda x)$, with $\lambda=(1-E^2)^{1/2}$, its derivative with respect to $E$ grows as $x/\lambda$, and a level whose threshold state is not normalizable reaches the threshold with zero slope \cite{KlausSimon1980}. The finite slope is thus a consequence of the Coulomb tail, which acts as a barrier for the state at $E\simeq-m$, as in the case of an extended nucleus \cite{Zeldovich1972}.

For $a=\alpha/2\pi$, Eq.~(\ref{eq:HF}) gives $dE/dZ=-0.109081$ for the $1s_{1/2}$ level, $-0.387118$ for the $2p_{1/2}$ level and $-0.060138$ for the $2s_{1/2}$ level. The finite differences $[E(Z_{\rm cr}-\delta)+1]/(-\delta)$ approach these values linearly in $\delta$, and for $\delta=10^{-3}$ they are $-0.109077$, $-0.387094$ and $-0.060137$. The Pauli term contributes $+0.0044$ for the $1s_{1/2}$ level and $+0.0102$ for the $2p_{1/2}$ level, so that the slope is dominated by the Coulomb term. The $2p_{1/2}$ level crosses the threshold about $3.5$ times faster than the $1s_{1/2}$ level, in agreement with the faster fall discussed above.

\section{Level crossings at zero energy}
\label{sec:zero}

Thaller conjectured that if $E_{n,k}$ vanishes for some $Z$ with $k<0$, then $E_{n+1,-k}$ vanishes for the same $Z$ \cite[p.~219]{Thaller1992}. With $a=\alpha/2\pi$, the $1s_{1/2}$ and $2p_{1/2}$, $2s_{1/2}$ and $3p_{1/2}$, and $3s_{1/2}$ and $4p_{1/2}$ levels vanish at $Z=143.920$, $175.653$ and $215.511$, that is, at $Z\alpha=1.050$, $1.282$ and $1.573$, in agreement with his Fig.~7.1. At $E=0$ Eqs.~(\ref{eq:radial1}) and (\ref{eq:radial2}) can be written as $\Psi'=A_k(x)\Psi$, with $\Psi=(U_1,U_2)^T$ and
\begin{equation}
A_k(x)=\sigma_1+\frac{1}{x}\left(-k\,\sigma_3+g\,i\sigma_2\right)+\frac{b}{x^2}\,\sigma_3,
\qquad g=Z\alpha,\quad b=\frac{aZ\alpha}{2},
\label{eq:Ak}
\end{equation}
where $i\sigma_2$ is the real matrix with entries $(i\sigma_2)_{12}=1$ and $(i\sigma_2)_{21}=-1$. Sveshnikov and Khomovskii noticed that the reflection of the radial variable exchanges the equations of the levels with $k$ and $-k$ \cite{Sveshnikov2013}. In the present notation, if $\Psi(x)$ solves the system for $x<0$, a direct substitution shows that
\begin{equation}
V_1(y)=U_2(-y),\qquad V_2(y)=-U_1(-y),\qquad y=-x>0,
\label{eq:reflection}
\end{equation}
solves the system with $k$ replaced by $-k$ for $y>0$. Under $x\to-x$ the terms in $1/x$ change sign and the terms in $1$ and $1/x^2$ do not, and the exchange of components in (\ref{eq:reflection}) compensates the change of sign of the Coulomb term. The energy enters $A_k$ in the same position as $g/x$ but without the factor $1/x$, so the reflection is a symmetry only at $E=0$. Consequently, $E=0$ is an eigenvalue of the radial operator $h_{-k}$ if and only if the system (\ref{eq:Ak}) for the same $k$ has a solution that decays at both ends of the negative half line. The problem is to relate this to the existence of a solution that decays at both ends of the positive half line, which is the condition for $E=0$ to be an eigenvalue of $h_k$. A continuation through $x=0$ along the real axis is not possible, since the origin is an essential singularity at which the decaying solutions vanish together with all their derivatives \cite{Sveshnikov2013}. We make the connection through the complex plane instead.

The coefficients of (\ref{eq:Ak}) are analytic in $\mathbb{C}\setminus\{0\}$, and both $x=0$ and $x=\infty$ are irregular singular points of rank one. The formal solutions are
\begin{equation}
\Psi\simeq e^{-b/x}x^{-k}\left[\binom{1}{0}+O(x)\right],\quad
\Psi\simeq e^{b/x}x^{k}\left[\binom{0}{1}+O(x)\right]\quad (x\to0),
\label{eq:formal0}
\end{equation}
\begin{equation}
\Psi\simeq e^{x}\left[\binom{1}{1}+O(x^{-1})\right],\quad
\Psi\simeq e^{-x}\left[\binom{1}{-1}+O(x^{-1})\right]\quad (x\to\infty).
\label{eq:formalinf}
\end{equation}
The exponents of $x$ are the diagonal elements of the $1/x$ coefficient in the basis that diagonalizes the leading term. They are integers at the origin and vanish at infinity, whereas at $E\neq0$ the solutions at infinity carry the factors $x^{\pm gE/\kappa}$, with $\kappa=(1-E^2)^{1/2}$. The absence of formal monodromy is the second special property of the zero energy, besides the reflection (\ref{eq:reflection}).

At both singular points the Stokes rays lie on the real axis. Let $Y_0^{\pm}$ and $Y_\infty^{\pm}$ be the fundamental matrices whose columns have the asymptotic forms (\ref{eq:formal0}) and (\ref{eq:formalinf}), in this order, in sectors slightly larger than the upper ($+$) and lower ($-$) half planes \cite{Wasow1965,Balser2000}. Near the positive axis the columns of $Y_0^{\pm}$ that decay at the origin coincide, and so do the columns of $Y_\infty^{\pm}$ that decay at infinity. With the corresponding statement for the negative axis, and since there is no formal monodromy, the Stokes matrices take the triangular forms
\begin{equation}
Y_0^-=Y_0^+\begin{pmatrix}1&s_0\\0&1\end{pmatrix},\quad
Y_\infty^-=Y_\infty^+\begin{pmatrix}1&0\\ s_\infty&1\end{pmatrix}\quad(\arg x\simeq0),
\label{eq:stokes1}
\end{equation}
\begin{equation}
Y_0^-=Y_0^+\begin{pmatrix}1&0\\ t_0&1\end{pmatrix},\quad
Y_\infty^-=Y_\infty^+\begin{pmatrix}1&t_\infty\\0&1\end{pmatrix}\quad(\arg x\simeq\pi).
\label{eq:stokes2}
\end{equation}
We denote these matrices by $S_0$, $S_\infty$, $T_0$ and $T_\infty$. The monodromy around the origin is $M=S_0T_0^{-1}$ in the basis $Y_0^+$, and it is conjugate to $S_\infty T_\infty^{-1}$ in the basis $Y_\infty^+$, so that
\begin{equation}
\mathrm{tr}\,M=2-s_0t_0=2-s_\infty t_\infty .
\label{eq:trace}
\end{equation}

We define the connection matrix in the upper half plane by $Y_\infty^+=Y_0^+C$. Since $A_k$ is real on the real axis and the formal series are real, $Y^-(x)=\overline{Y^+(\bar x)}$, and the matrix that connects $Y_0^-$ and $Y_\infty^-$ is $\bar C$. Computing it through the positive axis with (\ref{eq:stokes1}) and through the negative axis with (\ref{eq:stokes2}) gives
\begin{equation}
\bar C=S_0^{-1}CS_\infty=T_0^{-1}CT_\infty .
\label{eq:conj}
\end{equation}
Comparing the $(2,1)$ and $(1,2)$ entries of the two expressions we obtain
\begin{equation}
t_0\,C_{11}=-s_\infty\,C_{22},\qquad t_\infty\,C_{11}=-s_0\,C_{22}.
\label{eq:key}
\end{equation}

The eigenvalue conditions are read off from $C$. The solution that decays at $x\to0^+$ is the first column of $Y_0^+$, and the one that decays at $x\to+\infty$ is the second column of $Y_\infty^+$, which equals $C_{12}$ times the first column of $Y_0^+$ plus $C_{22}$ times the second. Hence $E=0$ is an eigenvalue of $h_k$ if and only if $C_{22}=0$. In the same way, on the negative axis the decaying solutions are the second column of $Y_0^+$ and the first column of $Y_\infty^+$, and by (\ref{eq:reflection}) $E=0$ is an eigenvalue of $h_{-k}$ if and only if $C_{11}=0$. If $\mathrm{tr}\,M\neq2$, Eq.~(\ref{eq:trace}) shows that the four Stokes multipliers are different from zero, and Eq.~(\ref{eq:key}) then gives
\begin{equation}
C_{22}=0\iff C_{11}=0 .
\label{eq:equivalence}
\end{equation}

Thus, whenever $\operatorname{tr}M\ne2$, $E=0$ is an
eigenvalue of $h_k$ if and only if it is an eigenvalue
of $h_{-k}$. This equivalence establishes the pairing of
zero eigenvalues under the stated monodromy condition.
For the pairs studied numerically, the eigenvalue curves
have distinct nonzero slopes at their common zero and
therefore cross at $E=0$. Their identification with
Thaller's indices is discussed below. The technical
conditions used in this argument are collected
in \ref{app:stokes}.

This pairing should be distinguished from the degeneracy of the Coulomb problem without the Pauli term. There the Biedenharn--Johnson--Lippmann operator maps the eigenfunctions with $k$ onto those with $-k$ and makes the $ns_{1/2}$ and $np_{1/2}$ levels degenerate for $n\geq2$ and $Z\alpha<1$ \cite[Sect.~7.4.4 and p.~218]{Thaller1992}. The Pauli term breaks this symmetry, and the levels that meet at $E=0$ are different, $1s_{1/2}$ with $2p_{1/2}$ instead of $2s_{1/2}$ with $2p_{1/2}$. The crossing at zero energy is therefore a consequence of the reflection (\ref{eq:reflection}), which exists only at $E=0$, and is unrelated to the Biedenharn--Johnson--Lippmann symmetry.

\begin{figure}[ht]
\centering
\includegraphics[width=\textwidth]{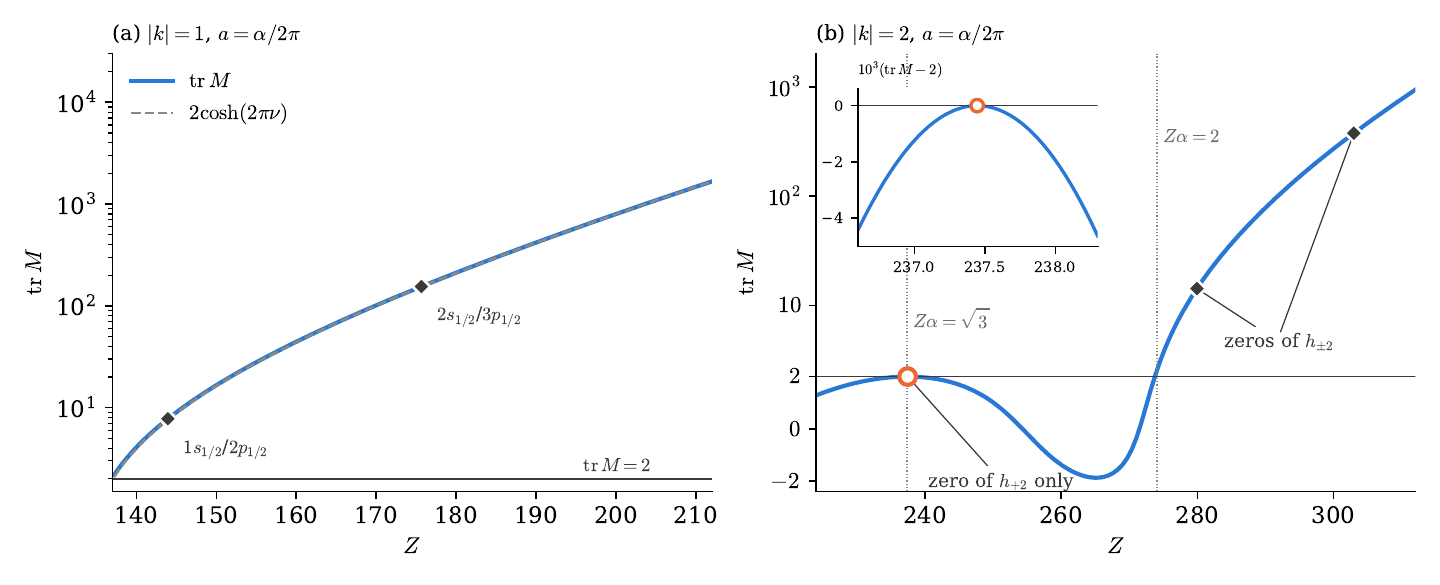}
\caption{Trace of the monodromy around the origin at $E=0$. (a) Channel $|k|=1$ with $a=\alpha/2\pi$, computed from the Laurent representation (\ref{eq:laurent}) (solid line), compared with the limit $2\cosh(2\pi\nu)$ for $b\to0$ (dashed line), which is indistinguishable on this scale. The diamonds mark the charges at which the $1s_{1/2}$ and $2p_{1/2}$ levels, and the $2s_{1/2}$ and $3p_{1/2}$ levels, cross at $E=0$, at $Z=143.920$ and $175.653$. (b) Channel $|k|=2$ with $a=\alpha/2\pi$, on an $\mathrm{arcsinh}$ scale. The diamonds mark the charges $Z=279.932$ and $302.976$ at which $h_{+2}$ and $h_{-2}$ both have a zero eigenvalue. The open circle marks the zero eigenvalue of $h_{+2}$ at $Z=237.445$, close to $Z\alpha=\sqrt3$, which has no partner in $h_{-2}$. There the trace reaches the value 2 from below, as shown in the inset, where the characteristic exponent is real and passes through an integer.}
\label{fig:trM}
\end{figure}

The condition on the monodromy can be made quantitative. Rescaling $x=b^{1/2}y$ in (\ref{eq:Ak}) gives
\begin{equation}
\frac{d\Psi}{dy}=\left[\frac{A_1}{y}+b^{1/2}\left(\frac{\sigma_3}{y^2}+\sigma_1\right)\right]\Psi,\qquad A_1=-k\,\sigma_3+g\,i\sigma_2 .
\label{eq:rescaled}
\end{equation}
Since the only singular points are $y=0$ and $y=\infty$, the system has solutions of the form $\Psi=\sum_n c_n\,y^{n+\rho}$, with Laurent series that converge for $0<|y|<\infty$. The coefficients satisfy
\begin{equation}
\left(n+\rho-A_1\right)c_n=b^{1/2}\left(\sigma_3\,c_{n+1}+\sigma_1\,c_{n-1}\right),
\label{eq:laurent}
\end{equation}
and the characteristic exponent $\rho$, defined up to sign and up to integers, gives $\mathrm{tr}\,M=2\cos(2\pi\rho)$. For $b\to0$ the system reduces to an Euler system with exponents $\pm i\nu$, so that $\rho\to i\nu$ and $\mathrm{tr}\,M\to2\cosh(2\pi\nu)$. Eliminating the coefficients with $n\neq0$ by the matrix continued fractions of \ref{app:stokes}, we obtain to second order in $b^{1/2}$
\begin{equation}
\rho=i\nu+\frac{2i\,g\,b}{\nu\,(1+4\nu^2)}+O(b^2),
\label{eq:rho2}
\end{equation}
\begin{equation}
\mathrm{tr}\,M=2\cosh(2\pi\nu)+\frac{8\pi g\,b\,\sinh(2\pi\nu)}{\nu\,(1+4\nu^2)}+O(b^2).
\label{eq:trM2}
\end{equation}
The first-order term vanishes, the correction does not depend on the sign of $k$, as required by the reflection (\ref{eq:reflection}), and it is positive, so that the Pauli term moves the trace away from the value 2. The continued fractions converge very fast. For $a=\alpha/2\pi$, truncation at $|n|=5$ reproduces the result of truncation at $|n|=40$ to twenty digits for $138\leq Z\leq400$ when $|k|=1$ and for $276\leq Z\leq400$ when $|k|=2$. At the $1s_{1/2}$--$2p_{1/2}$ crossing, $Z_\times=143.91997$ for $a=\alpha/2\pi$, we obtain $\mathrm{tr}\,M=7.775681005$, in agreement with a direct integration of (\ref{eq:Ak}) along circles $|x|=r$, which gives a real result independent of $r$ to twelve digits. Equation~(\ref{eq:trM2}) gives $7.775670$, and $2\cosh(2\pi\nu)=7.644611$. With $a_e$ we obtain $Z_\times=143.916408$ for $|k|=1$, in agreement with the value $143.916408350$ of Ref.~\cite{Sveshnikov2013}. The trace is shown in Fig.~\ref{fig:trM}.

 The condition $\mathrm{tr}\,M\neq2$ can be established without solving for $\rho$. Let $K(\rho)$ be the operator defined by the right side of Eq.~(\ref{eq:laurent}), $(Kc)_n=b^{1/2}(n+\rho-A_1)^{-1}(\sigma_3c_{n+1}+\sigma_1c_{n-1})$, and let $\Delta(\rho)=\det_2[1-K(\rho)]$ be its regularized determinant \cite{Simon2005}. Since $K(\rho)$ has no diagonal blocks, $\Delta(\rho)$ is the limit of the ordinary determinants of the truncations of $1-K(\rho)$. The argument used for Hill's equation \cite{Magnus1966} gives (\ref{app:stokes})
\begin{equation}
\mathrm{tr}\,M=2+2\,\Delta(0)\left[\cosh(2\pi\nu)-1\right].
\label{eq:hillid}
\end{equation}
Since $K(0)$ is real, $\Delta(0)$ is real, and $\mathrm{tr}\,M>2$ whenever $\Delta(0)>0$. For a Hilbert--Schmidt operator $A$ one has $|\det_2(1+A)-1|\leq\|A\|_2\exp[\tfrac12(\|A\|_2+1)^2]$ \cite{Simon2005}, so that $\Delta(0)>0$ whenever the right side of this inequality, evaluated with $K(0)$, is smaller than 1. The determinant does not change under the transformations $c_n\to d_nc_n$. The optimal constants $d_n$ grow as $|n|^{1/2}$, so that the transformation is not bounded on the whole space, but for every truncation $|n|\leq N$ it is a similarity of finite matrices, and the bound below holds for the truncated determinants uniformly in $N$ and passes to the limit $\Delta(0)$. Choosing the $d_n$ that minimize the Hilbert--Schmidt norm we obtain
\begin{equation}
\|K(0)\|_2^2=2b\sum_{n=-\infty}^{\infty}F_nF_{n+1},\qquad F_n=\frac{\left[2(n^2+\nu^2)+4k^2\right]^{1/2}}{n^2+\nu^2},
\label{eq:HSnorm}
\end{equation}
where $F_n$ is the Frobenius norm of $(n-A_1)^{-1}$.

For $a=\alpha/2\pi$ and $|k|=1$ the bound is smaller than $0.94$ for every $Z$ between $143$ and $1000$. We evaluated it with interval arithmetic on subintervals of $Z$ of length $0.5$, with the sum (\ref{eq:HSnorm}) truncated at $|n|=300$ and the remainder bounded by $F_nF_{n+1}\leq(2+4k^2/N^2)/[n(n+1)]$ for $n\geq N$. Therefore $\operatorname{tr}M>2$ for $143\le Z\le1000$,
and Eq.~(\ref{eq:equivalence}) establishes the pairing of zero eigenvalues
throughout this interval for $|k|=1$. For $|k|=2$ the bound is smaller than 1
for $290.5\le Z\le1000$. In the interval $278\leq Z\leq292$ we enclosed $\Delta(0)$ directly, computing the determinant of the truncation $|n|\leq300$ with interval arithmetic and bounding the remainder by $|\det_2(1+A)-\det_2(1+B)|\leq\|A-B\|_2\exp[\tfrac12(\|A\|_2+\|B\|_2+1)^2]$ \cite{Simon2005}, and we obtained $\mathrm{tr}\,M>7.82$. Levels with $k=-2$ and $k=+2$ reach $E=0$ together at $Z=279.931937$ and $302.976268$, both inside the certified range. For $Z\alpha\geq|k|$ the pairing also follows from the theorem of Ref.~\cite{Ling2026}, whose proof does not use the monodromy, and the certification is an independent check that gives in addition a lower bound on $\mathrm{tr}\,M$. The details of the interval computation are given in \ref{app:stokes}.

The equivalence (\ref{eq:equivalence}) concerns zero eigenvalues of operators. To identify which levels cross, we count the Pr\"{u}fer phase $\theta=\arctan(U_2/U_1)$ of each eigenfunction. The integer part of $|\theta(\infty)-\theta(0)|/\pi$ is the radial quantum number $n_r$, which is $0$ for the $1s_{1/2}$ and $2p_{3/2}$ levels, $1$ for the $2s_{1/2}$, $2p_{1/2}$, $3p_{3/2}$ and $3d_{3/2}$ levels, and so on, and it is constant along each branch $E(Z)$. For $a=\alpha/2\pi$ and $|k|=1$, the zero-energy states at $Z=143.920$, $175.653$ and $215.511$ have $n_r=0$ and $1$, $1$ and $2$, and $2$ and $3$ for $k=-1$ and $k=+1$, which are the pairs $1s_{1/2}$--$2p_{1/2}$, $2s_{1/2}$--$3p_{1/2}$ and $3s_{1/2}$--$4p_{1/2}$ of Thaller, in agreement with the theorem of Ref.~\cite{Ling2026}.

\begin{figure}[ht]
\centering
\includegraphics[width=0.85\textwidth]{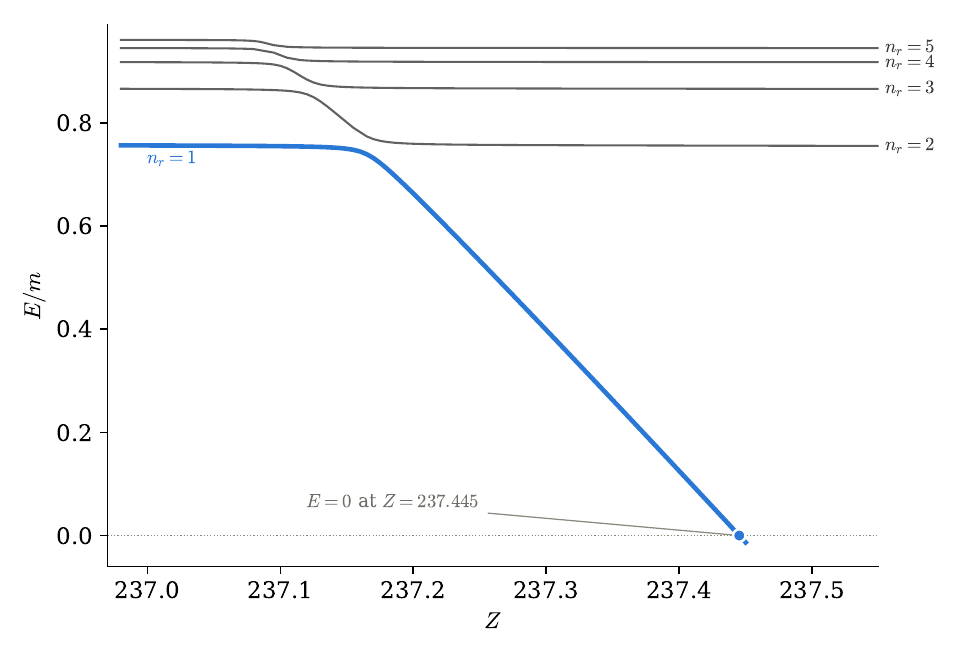}
\caption{Bound levels with $k=+2$ near $Z\alpha=\sqrt3$, for $a=\alpha/2\pi$. Each line joins eigenvalues with the same radial number $n_r$, obtained by counting the Pr\"{u}fer phase. The level with $n_r=1$ (thick line) crosses $E=0$ at $Z=237.445$, where $\mathrm{tr}\,M=2$, and the levels with $n_r\geq2$ take the energies previously occupied by the levels with $n_r-1$.}
\label{fig:k2}
\end{figure}

The channel $|k|=2$ behaves differently. Near $Z\alpha=\sqrt3$, where the exponents $\pm(4-Z^2\alpha^2)^{1/2}$ of the Coulomb problem differ by an integer, the level with $k=+2$ and $n_r=1$ leaves $E\simeq0.75$ near $Z=237.16$ and crosses $E=0$ at $Z=237.445$, where $\mathrm{tr}\,M=2$ to six digits, without a partner with $k=-2$ (Fig.~\ref{fig:k2}). Its descent is the last step of a sequence of narrow avoided crossings, which begins among the highest levels near $Z\simeq237.08$ and reaches the lowest one near $Z\simeq237.16$. After each of them the level with radial number $n_r$ takes the energy previously occupied by the level with $n_r-1$, so that the bound spectrum above $E\simeq0.75$ changes little while the eigenfunction at each energy gains a node.

 This is the shift in the eigenvalue numbers found by Kalf and Schmidt for $k>0$ near exceptional couplings \cite{KalfSchmidt2003,Schmidt2004}. As a consequence, the $2p_{3/2}$ level ($n_r=0$) is crossed at $Z=279.932$ by the $k=+2$ level with $n_r=2$, and the $3p_{3/2}$ level at $Z=302.976$ by the one with $n_r=3$. The radial quantum numbers of the paired states differ by two, as proved by Ling for $Z\alpha\geq|k|$ \cite{Ling2026}, and by continuity in $Z$ the partners are the $4d_{3/2}$ and $5d_{3/2}$ levels. In order of energy they are the lowest and second lowest bound levels with $k=+2$ that we find, so that a labeling in order of energy would reproduce Thaller's rule. The zero at $Z=237.445$ belongs to $k=+2$ and does not contradict the conjecture as Thaller formulated it, which goes from $k<0$ to $-k$. It shows, however, that the condition $\mathrm{tr}\,M\neq2$ can fail for the physical anomaly. This zero lies outside the range $Z\alpha\geq|k|$ of Ling's theorem, and Ling discusses its relation to the exceptional coupling $Z\alpha=\sqrt3$ of Schmidt \cite{Ling2026}.

Larger values of $a$ give further examples. For $a=0.05$ the operator $h_{+2}$ has a zero eigenvalue at $Z=241.3363$ without a partner in $h_{-2}$, and at this charge $\mathrm{tr}\,M=2$ to ten digits. The same happens for $a=0.3$ at $Z=262.0481$, a value of the anomaly outside the range $a<1/k^2$ of Ref.~\cite{Ling2026}. In all cases the zero without a partner belongs to $k>0$ and occurs at $Z\alpha<2$, where the levels with $|k|=2$ are still subcritical, and the equivalence (\ref{eq:equivalence}) fails exactly where the argument allows it to fail.

The exact crossing at $E=0$ relies on the reflection (\ref{eq:reflection}), which requires the coefficients of the radial equations to be analytic in $\mathbb{C}\setminus\{0\}$ with the parity properties of Eq.~(\ref{eq:Ak}). The Uehling potential (\ref{eq:uehling}), which contains $\ln x$, does not have them. With this potential the charges at which the $1s_{1/2}$ and $2p_{1/2}$ levels reach $E=0$ become $143.626$ and $143.229$, and the two levels cross away from zero energy.

\section{Range of validity}
\label{sec:validity}

The Pauli term with a constant coefficient $a$ describes the anomalous moment only for momentum transfers small compared with $m$. At shorter distances the form factor $F_2(q^2)$ decreases, and the effective interaction is screened, as discussed by Roenko and Sveshnikov \cite{Roenko2018}. The core radius (\ref{eq:core}) is $r_0\simeq0.26$~fm for $Z\simeq160$ and $a=\alpha/2\pi$, well below the Compton wavelength $1/m\simeq386$~fm and below the radius of a nucleus with $Z\simeq160$, of about $8$~fm. The phase $\varphi_{\rm in}$ in Eq.~(\ref{eq:inner}) is therefore fixed at momentum transfers of order $1/r_0\sim10^3\,m$, where the form factor is already strongly reduced, and the critical charges of Table~\ref{tab:zcr} refer to the model with a constant anomaly and not to the radiative corrections of a physical point nucleus. For real nuclei the finite size therefore dominates the short-distance physics, and the Pauli term gives only a small correction to the critical charge. For an extended nucleus with $Z=170$ and radius $9.24$~fm, Sveshnikov and Khomovskii found a shift of about $1.5$ units \cite{Sveshnikov2013}.

The Pauli term is not the only radiative correction of first order in $\alpha$. Vacuum polarization modifies the Coulomb field of the nucleus, and its contribution linear in the external field is described by the Uehling potential,
\begin{equation}
\Delta V_{\rm U}(x)=-\frac{Z\alpha}{x}\,\frac{2\alpha}{3\pi}\int_1^\infty du\,e^{-2xu}\left(1+\frac{1}{2u^2}\right)\frac{\sqrt{u^2-1}}{u^2},
\label{eq:uehling}
\end{equation}
which behaves as $-(Z\alpha/x)(2\alpha/3\pi)\left[\ln(1/x)-\gamma_E-5/6\right]$ for $x\ll1$. The one-loop terms of higher order in $Z\alpha$, the Wichmann--Kroll correction, are not negligible for $Z\alpha\gtrsim1$ \cite{Mohr1998} and are not included here. A complete treatment at first order in $\alpha$ requires the self-energy, which contains the anomalous moment with its full momentum dependence. Zaytsev, Yerokhin, Keitel and Oreshkina computed the self-energy and vacuum polarization corrections to all orders in $Z\alpha$ for an extended nucleus, including the region where the $1s_{1/2}$ and $2p_{1/2}$ levels have entered the lower continuum \cite{Zaytsev2026}. They found that the real part of the total correction is negative, so that these corrections hasten the diving, as the Uehling term does in Table~\ref{tab:zcr}. From the imaginary part of the correction they also conjectured that near the threshold the probability of pair creation may differ appreciably from the prediction of the Dirac equation. Unlike the Pauli term, the Uehling correction is valid at all distances, and it may be added to the Coulomb potential in Eqs.~(\ref{eq:radial1}) and (\ref{eq:radial2}) as a modification of the external field. It is attractive and grows only logarithmically toward the origin, so it does not change the short-distance structure of the problem, which is fixed by the tensor coupling. The modified potential satisfies the conditions of Behncke's theorem, namely a constant sign near the origin and $rV'(r)\to\infty$, $|V'(r)/V(r)|\to\infty$ as $r\to0$ \cite{Behncke1980,Gesztesy1985}, so that the Hamiltonian with the Uehling correction remains essentially self-adjoint. This calculation was first carried out in Ref.~\cite{Almeida1984}. We include $\Delta V_{\rm U}$ both in the potential and in the electric field that enters the Pauli term, whose coefficient then behaves as $\ln(1/x)/x^2$ near the origin (\ref{app:numerics}). The resulting critical charges are given in Table~\ref{tab:zcr}. The Uehling correction lowers $Z_{\rm cr}$ by $0.5$ to $0.9$ units, about $0.3\%$, and the $2p_{1/2}$ level still reaches the lower continuum about twelve units before the $1s_{1/2}$ level. The conclusions of Sec.~\ref{sec:ordering} are therefore not affected by this correction.
The results of this work should thus be read as properties of the point-nucleus problem defined by Eqs.~(\ref{eq:radial1}) and (\ref{eq:radial2}). This is the problem studied in Refs.~\cite{Behncke1980,Gesztesy1985,KalfSchmidt2003,Kapengut2026}, and it is well posed for every $Z$. The inversion of the level ordering found in Sec.~\ref{sec:ordering} is a short-distance effect, which disappears when the nuclear radius exceeds the core radius.

\section{Conclusions and perspectives}
\label{sec:conclusions}

We have studied the Coulomb--Dirac problem of a point nucleus with an anomalous magnetic moment beyond $Z\alpha=1$. By completing the reflection argument of Sveshnikov and Khomovskii with the Stokes structure of the radial equations, we have proved that the radial operators with $k$ and $-k$ have a zero eigenvalue at the same charge whenever the monodromy around the origin has trace different from 2, and we have established this condition for the physical anomaly in the charge ranges given in Sec.~\ref{sec:zero}. The radial quantum numbers of the paired states, obtained by counting the Pr\"ufer phase, agree with the shift $|k|$ proved by Ling \cite{Ling2026}.
We have also found an unpaired zero in the $k=+2$ channel
near $Z\alpha=\sqrt{3}$, where $\operatorname{tr}M=2$.
This zero does not contradict the conjecture as formulated
for $k<0$. In addition, we have derived a leading-order matching condition for the critical charges, which explains why the $p_{1/2}$ levels reach the lower continuum before the $s_{1/2}$ levels, we have found numerically that the levels reach the threshold with the finite slope given by the Hellmann--Feynman formula, and we have shown that the Uehling correction removes the exact crossing at zero energy.

For the special-relativistic problem, these results complement the answer given by Ling \cite{Ling2026} to the question of Ref.~\cite{Kapengut2026} on the exact location of the crossings, and they give numerical answers, supported by analytic arguments, to the questions on the slope at the threshold and on the ordering of the low-lying levels. A proof of the condition $\mathrm{tr}\,M\neq2$ for all values of $a$, and a complete proof of the differentiability at the threshold, require further study. An extension of the present work consists in applying the same matching procedure to the Reissner--Weyl--Nordstr\"{o}m spacetime of Ref.~\cite{Kapengut2026}, where it remains to be seen whether the metric factors preserve the reflection (\ref{eq:reflection}), since there the leading powers of the solutions at the origin no longer depend on the sign of $k$ \cite{Ling2026}, and to the resonances that appear after the levels have entered the lower continuum.


\textit{Note added.} This work was carried out independently of Ref.~\cite{Ling2026}, which appeared on arXiv on December 8, 2026, shortly before the first version of the present paper. Ling proves the zero-energy pairing for $Z\alpha\geq|k|$ by an explicit intertwiner and determines the shift of the radial quantum number. The relation between the two approaches is discussed in Secs.~\ref{sec:intro} and \ref{sec:zero}.

\section*{Acknowledgments}

The author recalls with gratitude Julio Auto-Neto, who supervised the 1990 work on which the present article is based. The author wishes to express sincere gratitude to the Conselho Nacional de Desenvolvimento Cient\'{i}fico e Tecnol\'{o}gico (CNPq) and Funda\c{c}\~{a}o Cearense de Apoio ao Desenvolvimento Cient\'{i}fico e Tecnol\'{o}gico (FUNCAP) for their valuable support through grants Project UNI-00210-00230.01.00/23 (FUNCAP), 303438/2026-6 (CNPq/PQ) and  420854/2025-8 (CNPq).

\textit{Use of AI tools.} This work made use of Claude (Anthropic, model claude-opus-5-5), accessed via the Claude desktop application in October--December 2026. Based on author prompts, the tool was used to assist with analytical derivations, numerical checks via Python scripts, and drafting and editing the manuscript. All analytical results were checked by the author, and all numerical outputs were reproduced by rerunning the scripts. The author takes full responsibility for the content of this paper.

\section*{Data Availability Statement}
The Python scripts used in this work, including those of the interval certification, are provided as supplementary material.

\section*{Conflict of Interest Statement}
The author declares that there is no conflict of interest regarding the publication of this paper.

\appendix
\section{Numerical method}
\label{app:numerics}

Equations~(\ref{eq:radial1}) and (\ref{eq:radial2}) are integrated in the variable $s=\ln x$. The inner solution starts at $x_i=aZ\alpha/80$ with $U_1=1$ and $U_2=-x_i/a$, which is the leading behavior of the regular solution (\ref{eq:whittaker}), and is integrated outward. The solution that grows outward is the regular one, so that the outward integration is stable. At $E=-1$ the outer solution starts at $x_e=600/Z\alpha$ with $U_1=1$ and $U_2=-(2x_e/Z\alpha)^{1/2}$, the leading behavior of Eq.~(\ref{eq:bessel}), and is integrated inward. For $E>-1$ the outer solution starts from $U_2/U_1=-\kappa/(1+E)$, with $\kappa=(1-E^2)^{1/2}$. The critical charges and the eigenvalues are the zeros of the Wronskian $U_1^{\rm in}U_2^{\rm out}-U_2^{\rm in}U_1^{\rm out}$ at the matching point $x_m=1$. We use the LSODA integrator with relative tolerance $10^{-12}$. Changing $x_i$ by a factor of two, $x_e$ by a factor of two and $x_m$ from $1$ to $0.3$ leaves the critical charges unchanged to the fourth decimal place. An independent integration of the Pr\"{u}fer phase $\theta=\arctan(U_2/U_1)$ with an eighth-order Runge--Kutta method reproduces all values to the fifth decimal place.

With the Uehling correction the coefficient of the Pauli term near the origin acquires a factor $1+(2\alpha/3\pi)[\ln(1/x)+O(1)]$, and the ratio $U_2/U_1$ of the regular solution changes by a relative amount of order $\alpha$. We use the same initial condition. Any admixture of the irregular solution introduced at $x_i$ is suppressed by a factor of order $\exp(-aZ\alpha/x_i)=e^{-80}$ when the solutions are integrated outward, and changing $x_i$ by factors of $1/2$ and $2$ leaves the critical charges with the Uehling correction unchanged to the fourth decimal place. The function $\Delta V_{\rm U}$ and its derivative are tabulated on a logarithmic grid for $10^{-9}\leq x\leq60$.

The monodromy matrix of Sec.~\ref{sec:zero} is obtained by integrating $d\Psi/d\theta=ixA_k(x)\Psi$ along $x=re^{i\theta}$, $0\le\theta\le2\pi$, from $\Psi=1$. The results for $0.02\le r\le1$ agree to twelve digits.

\section{Conditions used in the Stokes argument}
\label{app:stokes}

The existence of fundamental matrices with the asymptotic forms (\ref{eq:formal0}) and (\ref{eq:formalinf}) in sectors of opening slightly larger than $\pi$ follows from the theorem of Sibuya for irregular singular points of rank one \cite{Wasow1965,Balser2000}. The columns that are recessive on a Stokes ray are unique up to normalization, which gives the triangular form of the Stokes matrices (\ref{eq:stokes1}) and (\ref{eq:stokes2}), and the absence of formal monodromy gives unit diagonal elements. With the normalizations (\ref{eq:formal0}) and (\ref{eq:formalinf}), $\det Y_0^\pm=1$ and $\det Y_\infty^\pm=-2$, so that $\det C=-2$, and at a crossing, where $C_{11}=C_{22}=0$, one has $C_{12}C_{21}=2$. The relation $\bar S_0=S_0^{-1}$ that follows from $Y^-(x)=\overline{Y^+(\bar x)}$ shows that the Stokes multipliers are purely imaginary, and Eq.~(\ref{eq:conj}) shows that $C_{11}$ and $C_{22}$ are real. For every $Z$, Eq.~(\ref{eq:key}) also gives $C_{11}/C_{22}=-s_\infty/t_0$ whenever $t_0\neq0$.

With $\epsilon=b^{1/2}$, the recursion (\ref{eq:laurent}) is solved by $c_n=R_nc_{n-1}$ for $n\geq1$ and $c_n=L_nc_{n+1}$ for $n\leq-1$, with
\begin{equation}
R_n=\left[(n+\rho)-A_1-\epsilon\,\sigma_3R_{n+1}\right]^{-1}\epsilon\,\sigma_1,\qquad
L_n=\left[(n+\rho)-A_1-\epsilon\,\sigma_1L_{n-1}\right]^{-1}\epsilon\,\sigma_3 .
\label{eq:cf}
\end{equation}
The equation for $n=0$ then requires
\begin{equation}
\det\left[\rho-A_1-\epsilon\,\sigma_3R_1(\rho)-\epsilon\,\sigma_1L_{-1}(\rho)\right]=0 .
\label{eq:hill}
\end{equation}
For $|n|$ larger than $|\rho|+\|A_1\|$ the matrices $R_n$ and $L_n$ are of order $\epsilon/|n|$, and the continued fractions converge faster than geometrically. To second order in $\epsilon$, $R_1=\epsilon\,[(1+\rho)-A_1]^{-1}\sigma_1$ and $L_{-1}=\epsilon\,[(\rho-1)-A_1]^{-1}\sigma_3$, and first-order perturbation theory for the eigenvalue $i\nu$ of $A_1$, with right eigenvector $(g,\,k+i\nu)^T$, gives Eq.~(\ref{eq:rho2}).

To derive Eq.~(\ref{eq:hillid}) we note that $(n+\rho-A_1)^{-1}=(n+\rho+A_1)/[(n+\rho)^2+\nu^2]$, since $A_1^2=-\nu^2$. The blocks of $K(\rho)$ are of order $b^{1/2}/|n|$, so that $K(\rho)$ is a Hilbert--Schmidt operator and $\Delta(\rho)$ is analytic except at $\rho=-n\pm i\nu$, where a single block row of $K$ has a simple pole and $\Delta$ has at most a simple pole. A shift of $\rho$ by an integer relabels the coefficients, so $\Delta$ is periodic with period 1, and $\Delta(\rho)\to1$ uniformly as $|{\rm Im}\,\rho|\to\infty$, since $\|K(\rho)\|_2\to0$. As in the classical treatment of Hill's equation \cite{Magnus1966}, the function $\Delta(\rho)-c_1\cot\pi(\rho-i\nu)-c_2\cot\pi(\rho+i\nu)$, with the constants $c_{1,2}$ chosen to cancel the poles, is entire, periodic and bounded, hence constant. The limits ${\rm Im}\,\rho\to\pm\infty$ give $c_2=-c_1$ and fix the constant at 1, and with $\cot u-\cot v=\sin(v-u)/(\sin u\sin v)$ we obtain $\Delta(\rho)[\cos2\pi\rho-\cosh2\pi\nu]=\cos2\pi\rho-C$. The zeros of $\Delta$ are the characteristic exponents, for which the Laurent series converges, so that $C=\cos2\pi\rho_*=\tfrac12\mathrm{tr}\,M$, and setting $\rho=0$ gives Eq.~(\ref{eq:hillid}). Equation~(\ref{eq:HSnorm}) follows from $\|(n-A_1)^{-1}\sigma_{1,3}\|_2=F_n$ and from the minimization of $\epsilon^2(r^2F_n^2+F_{n+1}^2/r^2)$ over the ratio $r=d_n/d_{n+1}$ for each pair of neighboring blocks. The interval computations use the interval arithmetic of the mpmath library with 30 significant digits and outward rounding. For the bound (\ref{eq:HSnorm}) the charge range is divided into subintervals of length $0.5$, on which $g$, $b$ and $\nu$ are intervals, and the largest upper end of the bound is $0.9387$ for $|k|=1$ on $143\leq Z\leq1000$ and $0.9820$ for $|k|=2$ on $290.5\leq Z\leq1000$. For the direct enclosure the range $278\leq Z\leq292$ is divided into subintervals of length $0.25$, the determinant of the truncation $|n|\leq300$ is computed by block elimination of the tridiagonal matrix, and the remainder is bounded with the tail estimate given after Eq.~(\ref{eq:HSnorm}). The smallest lower end of $\mathrm{tr}\,M$ obtained in this range is $7.822$. The scripts are available as supplementary material.


\end{document}